\pdfoutput=1
\documentclass[letterpaper, 10 pt, conference]{ieeeconf}
\IEEEoverridecommandlockouts

\usepackage{cite}
\usepackage{amsmath,amssymb,amsfonts}

\usepackage{amsthm}
\let\labelindent\relax
\usepackage{enumitem}
\usepackage{graphicx}
\usepackage{textcomp}
\usepackage{xcolor}
\usepackage{booktabs}
\usepackage{balance}
\usepackage{bm}
\usepackage{mathtools}

\graphicspath{{images/}}

\newcommand{\R}{\mathbb{R}}
\newcommand{\T}{^{\top}}
\newcommand{\half}{\tfrac{1}{2}}
\newcommand{\norm}[1]{\lVert #1 \rVert}
\newcommand{\calA}{\mathcal{A}}
\newcommand{\calU}{\mathcal{U}}
\newcommand{\umin}{\underline{u}}
\newcommand{\umax}{\overline{u}}
\newcommand{\uref}{u_{\mathrm{ref}}}
\newcommand{\an}{\mathrm{an}}
\newcommand{\code}[1]{\texttt{#1}}

\theoremstyle{remark}
\newtheorem*{remark}{Remark}

\newtheorem{definition}{Definition}
\newtheorem{theorem}{Theorem}

\begin{document}

\title{Amortized Nonlinear Model Predictive Control\\ with High-Order Control
Barrier Function Safety}

\author{Francesco Pillitteri$^{1,*}$, Flavia Sofia Acerbo$^{2}$, Alex Gonz\'alez-Garc\'ia$^{2}$, and Alberto Bemporad$^{1}$%
\thanks{$^{1}$IMT School for Advanced Studies, Lucca, Italy.}%
\thanks{$^{2}$KU Leuven -- Flanders Make@KU Leuven, Leuven, Belgium.}%
\thanks{$^{*}$Corresponding author: {\tt\small francesco.pillitteri@imtlucca.it}}}

\maketitle

\begin{abstract}
To approximate a complex nonlinear model predictive
control (NMPC) law so that it can be solved online by quadratic programming (QP)
instead of nonlinear programming (NLP), 
we propose an architecture based on a neural network 
that generates a strictly convex quadratic approximation of the finite-horizon objective
function, with safety constraints analytically assembled as high-order
control barrier functions (HOCBFs) from a continuous-time control-affine
model. Training is performed through a differentiable QP layer to jointly learn
a Cholesky-factor residual, which guarantees strict convexity for any network output,
and the barrier coefficients. On a surface vessel and a robotic manipulator, the method
substantially closes the cost gap to the underlying NLP relative to a
minimally invasive safety filter such as BarrierNet, while satisfying the
collision-avoidance constraints, achieving $20\times$--$118\times$ speed-ups
over NMPC on the nominal benchmarks and up to $256\times$ at longer prediction horizons.
\end{abstract}

\section{Introduction}

Safety-critical robots need controllers that run in real time, plan over a
horizon, and provably satisfy constraints, requirements that are often hard to reconcile. 
Model predictive control (MPC) meets them by solving a finite-horizon optimal
control problem at each sampling instant and applying its first input
\cite{rawlings2017}. For generic nonlinear plants and constraints, this
requires solving a nonlinear program (NLP) at every step, at
usually much higher cost than the linear-quadratic case
which requires instead solving a simpler quadratic program (QP).

Rather than solving the NLP online, by using the so-called 
{\it amortized optimization}~\cite{amos2023} approach,
one can replace the optimizer with a
function approximator, usually a feedforward neural network, which enables fast inference once
trained offline. However, preserving closed-loop guarantees is challenging, and proposed
strategies include a predictive safety filter~\cite{wabersich2021}, a warm
start preserving solver feasibility~\cite{sambharya2024}, and a
differentiable QP layer~\cite{amos2017}. Following the latter, 
\cite{pillitteri2026anmpc} approximates the control law via a
residual-corrector architecture, where a network corrects an analytic QP
baseline to match the NLP solution; however, constraints are enforced only
over a single step, invalidating horizon-wide safety for safety-critical
tasks.

Control barrier functions (CBFs) \cite{ames2019} and their high-order
counterparts (HOCBFs) \cite{xiao2022} suit this role: both give control
invariance and an input-affine, QP-encodable condition. BarrierNet
\cite{xiao2023} turns a CBF-QP into a differentiable layer and learns its
nominal control and gains, but it is not tailored to NMPC approximations, learning
an action for the safety filter to project without exploiting the NLP
associated with NMPC.

This work combines amortized NMPC with HOCBF safety constraints:
\begin{enumerate}[leftmargin=1.4em]
  \item We derive a successor-state Gauss--Newton anchor and Cholesky residual
    parameterization guaranteeing a strictly convex QP for any network
    output, generalizing \cite{pillitteri2026anmpc} beyond input-affine models.
  \item We learn the expensive finite-horizon cost while keeping the one-step
    cost and HOCBF constraints exact, preserving forward-invariance rather
    than a one-step guarantee.
  \item We jointly learn the HOCBF coefficients with the objective,
    since the CBF certificate holds for any positive value.
  \item We evaluate the amortized controllers against the NLP on an
    autonomous surface vessel (ASV) and a robotic manipulator performing
    collision-free path tracking, matching NLP performance at a fraction of
    the computation time.
\end{enumerate}

The paper is organized as follows.
Section~\ref{sec:problem} formulates the problem, Section~\ref{sec:method}
presents the amortized safe NMPC and training, Sections~\ref{sec:vessel}
and~\ref{sec:second} report ASV and manipulator results, and
Section~\ref{sec:conc} concludes the paper.

\paragraph*{Notation}
We denote by $I_n$ the identity matrix of order $n$ and by $\mathrm{diag}(v)$
the diagonal matrix formed from vector $v$. For $Q=Q\T\succ0$,
$\norm{a}_Q^2:=a\T Qa$, and $\mathrm{chol}(Q)$ denotes the lower-triangular
Cholesky factor. The function $\mathrm{sp}(t)=\log(1+e^t)$ is the softplus, and
$\mathrm{tril}(\cdot)$ forms a lower-triangular matrix from a vector of its
entries. $L_fh$ is the Lie derivative of $h$ along $f$.

\section{Problem Formulation}
\label{sec:problem}

\subsection{Prediction models and constraints}

For MPC predictions, we consider the discrete-time prediction model
\begin{equation}
  x_{k+1}=F(x_k,u_k),
  \label{eq:dyn}
\end{equation}
where $x_k\in\R^{n_x}$ is the state and $u_k\in\R^{n_u}$ the control input,
that we assume differentiable with respect to $u$; in parallel, to construct 
safety constraints, we consider its continuous-time control-affine model
counterpart
\begin{equation}
  \dot x=f_c(x)+g_c(x)u.
  \label{eq:dyn_cont}
\end{equation}
We want to take into account box constraints on the input,
$\calU=\{u:\umin\le u\le\umax\}$, and state-dependent inequalities
that are affine in the current input,
\begin{equation}
  A(x_k)u_k \le b(x_k).
  \label{eq:affinein}
\end{equation}

\subsection{Receding-horizon optimal control problem}

At time step $k$, given the measured state $\hat x_k$ and a task reference $r$, the NMPC controller solves
\begin{equation}
\begin{aligned}
  \min_{\{x_j\},\{u_j\}}\quad & \sum_{j=0}^{N-1}\ell(x_j,u_j;r)+\ell_f(x_N;r)\\
  \text{s.t.}\quad & x_{j+1}=F(x_j,u_j),\quad j=0,\dots,N-1,\\
  & x_0=\hat x_k,\\
  & u_j\in\calU,\quad j=0,\dots,N-1,\\
  & A(x_j)u_j\le b(x_j),\quad j=0,\dots,N-1.
\end{aligned}
\label{eq:ocp}
\end{equation}
In~\eqref{eq:ocp},the stage cost is defined as
\begin{equation}
  \ell(x,u;r)=\norm{\rho(x;r)}^2+(u - \uref)^\top R(u - \uref)
  \label{eq:cost}
\end{equation}
where $\rho:\R^{n_x}\to\R^{n_r}$ is a smooth residual map including
tracking terms, such as desired position or speed, and $R=R'\succ0$
penalizes deviations of the input from a corresponding reference $\uref$.

\subsection{HOCBF safety constraints}
\label{sec:hocbf}
Let $\mathcal{C} := \{{x} \mid h(x) \geq 0\}$ be the set of safe states,
where $h : \mathbb{R}^{n_x} \rightarrow \mathbb{R}$ is continuously differentiable
and satisfies the following definition.
\begin{definition}[Control Barrier Function (CBF)]
    $h : \mathbb{R}^{n_x} \rightarrow \mathbb{R}$ is a candidate CBF for system \eqref{eq:dyn_cont} if there exists a class-$\mathcal{K}$ function $\alpha$ such that
\[
    \sup_{u \in \mathcal{U}}\, \dot{h}(x,u) + \alpha(h(x)) \geq 0,\ \forall x \in \mathcal{C}
\]
where $\dot{h}(x,u) = L_{f_c} h(x) + L_{g_c} h(x)\, u$, with Lie derivatives $L_{f_c}h(x) = \nabla h(x)^T f_c(x)$ and $L_{g_c}h(x) = \nabla h(x)^T g_c(x)$.
\end{definition}
\noindent We will set $\alpha(h(x)) := \gamma h(x)$, $\gamma > 0$ in the sequel.

For a constraint with \emph{relative degree} $m$, $L_gL_f^{m-1}h(x) \neq 0$, i.e., such that we need to differentiate $h(x)$ $m$ times 
along the system dyamics until the control input appears explicitly, so that we can use the CBF as a QP constraint 
over $u$, we use barrier functions defined as follows.

\begin{definition}[High-Order Control Barrier Function (HOCBF) \cite{xiao2022}]
Let $\psi_0 := h$ and define a sequence of CBFs $\psi_i : \mathbb{R}^{n_x} \rightarrow \mathbb{R}, \; i \in \{1,\dots,m\}$ in the form $\psi_i(x) = \dot{\psi}_{i-1}(x) + \alpha_i (\psi_{i-1}(x))$. Let the corresponding safe sets be $C_i := \{x \in \mathbb{R}^{n_x}: \psi_{i-1}(x) \geq 0 \}$, $i \in \{1,\dots,m\}$. Function $h$ is a candidate HOCBF of relative degree $m$ for system \eqref{eq:dyn_cont} if there exist $(m-1)^{th}$ order differentiable class-$\mathcal{K}$ functions $\alpha_i \; i \in \{1,\dots,m\}$ such that:
\[
    \sup_{u \in \mathcal{U}}\, \dot\psi_{m-1}(x,u) + \alpha_m(\psi_{m-1}(x)) \geq 0,\ \forall x \in \bigcap_{i=1}^m C_i
\]
where $\dot\psi_{m-1}(x,u) = L_{f_c}\psi_{m-1}(x) + L_{g_c}\psi_{m-1}(x)\,u$, with $L_{g_c}\psi_{m-1}(x) = L_{g_c}L_{f_c}^{m-1}h(x) \neq 0$ by definition of relative degree $m$.
\end{definition}
\noindent As before, $\alpha_i(\psi_{i-1}(x)) := \gamma_i \psi_{i-1}(x)$, $\gamma_i>0$, in practice. 
Throughout this paper, we will focus on $m=2$, so that
\begin{equation}
\begin{aligned}
    \psi_2(x,u) = {}& L_{f_c}^2h(x) + L_{g_c}L_{f_c}h(x)\,u \\
    &+ (\gamma_1+\gamma_2)L_{f_c}h(x) + \gamma_1\gamma_2\,h(x),
\end{aligned}
\label{eq:hocbf2}
\end{equation}
leads to linear constraints as in~\eqref{eq:affinein}. 

\begin{theorem}[Safety guarantee \cite{xiao2022}]
If $x(t_0) \in \bigcap_{i=1}^m C_i$ and $u:\mathbb{R} \rightarrow \mathcal{U}$,
locally Lipschitz in continuous time $t$, satisfies the HOCBF condition above for all $t\geq t_0$, then $h(x(t)) \geq 0$ for all $t \geq t_0$.
\end{theorem}
As the safety guarantee only relies on each $\alpha_i$ being a valid class-$\mathcal{K}$ function at every instant $t$, $\alpha_i$ (or $\gamma_i>0$) can be varied also online~\cite{xiao2022ada}.

\section{Amortized Safe NMPC}
\label{sec:method}
Based on the NMPC and HOCBF setup described in the previous sections, we now introduce 
the proposed amortized safe NMPC approach.

\subsection{From the Finite-Horizon Problem to a Single-Step QP}
\label{sec:decomp}

Define the cost-to-go
\begin{equation}
\begin{aligned}
  V_{N-1}(z; r) = \inf_{\{x_j\}, \{u_j\}} \quad & \sum_{j=1}^{N-1} \ell(x_j, u_j; r) + \ell_f(x_N; r) \\
  \text{s.t.} \quad & x_1 = z, \quad x_{j+1} = F(x_j, u_j), \\
  & u_j \in \mathcal{A}(x_j), \quad j = 1, \dots, N-1,
\end{aligned}
\label{eq:tail}
\end{equation}
where $\mathcal{A}(x)$ denotes the set of admissible inputs at state~$x$;
we define $\mathcal{X}_{N-1}=\{z:$ \eqref{eq:tail} is feasible$\}$, and set $V_{N-1}(z; r) = +\infty$ if $z\not\in\mathcal{X}_{N-1}$. By the principle of optimality, the first optimal input of \eqref{eq:ocp} satisfies
\begin{equation}
  u_0^\star(x_0, r) \in \arg\min_{u \in \mathcal{A}(x_0)} \; \Bigl\{ \ell(x_0, u; r) + V_{N-1}\bigl(F(x_0, u); r\bigr) \Bigr\}.
\label{eq:dp_mpc}
\end{equation}
Problem \eqref{eq:dp_mpc} contains only $n_u$ decision variables, with explicit constraints restricted to the instantaneous admissible set $\mathcal{A}(x_0)$. 
Clearly, the objective in~\eqref{eq:dp_mpc} is finite if and only if $F(x_0, u) \in \mathcal{X}_{N-1}$.

Rather than attempting to approximate the intractable function $V_{N-1}$, we retain the single-step structure of \eqref{eq:dp_mpc} and aim at learning a parametric quadratic program (QP) with only $n_u$ decision variables
\begin{equation}
  \hat{u}_0 = \arg\min_{u \in \mathcal{A}(x_0)} \; \tfrac{1}{2} \, u^\top H_\theta u + c_\theta^\top u,
  \label{eq:qp}
\end{equation}
where $H_\theta = H_\theta(x_0, r)$ and $c_\theta = c_\theta(x_0, r)$, whose solution $\hat{u}_0$ 
will be used to approximate $u_0^\star(x_0, r)$.

Since~\eqref{eq:qp} is solved over $\mathcal{A}(x_0)$, there is no guarantee that $F(x_0, \hat{u}_0) \in \mathcal{X}_{N-1}$. This gap motivates augmenting $\mathcal{A}(x_0)$ with CBF constraints to render the safe set $\mathcal{C}$ forward invariant; we emphasize that forward invariance of $\mathcal{C}$ does not inherently guarantee recursive feasibility of the original finite-horizon problem \eqref{eq:ocp},
since that would require the existence of a feasible $N$-step trajectory
satisfying stage and terminal constraints.

\subsection{Analytic Gauss--Newton Anchor}
\label{sec:anchor}
Learning $H_\theta$ and $c_\theta$ directly from data can be challenging from an optimization perspective. Instead, we construct an analytic {\it anchor} from the one-step successor-state surrogate
\begin{equation}
J_{1}(x_0,u;r)
=
\norm{\rho(F(x_0,u);r)}^2
+
\norm{u - \uref}_R^2,
\label{eq:greedy}
\end{equation}
which captures the immediate state-dependent cost directly manipulable by $u$. In this way, the learned residual network is asked solely to capture higher-order coupling and remaining finite-horizon effects over the horizon $N$.

\paragraph*{Surrogate Linearization and Gauss--Newton QP}
For a given state-reference pair $(x_0,r)$, let $f_0 = F(x_0,0)$ and nominal residual $\rho_0 = \rho(f_0;r)$. The sensitivity of the residual with respect to the input at $u=0$ is given by
\[
S = \left.\partial_u \rho(F(x_0,u);r)\right|_{u=0}
  = \left.\partial_x \rho(x;r)\right|_{x=f_0} \left.\partial_u F(x_0,u)\right|_{u=0}.
\]
Linearizing the tracking residual around the nominal input $u=0$ 
yields $\rho(F(x_0,u);r) = \rho_0 + Su + \mathcal{O}(\norm{u}^2)$. Substituting this into \eqref{eq:greedy} 
and dropping constant terms gives the quadratic surrogate
\begin{equation}
J_1(x_0,u;r) \approx \frac{1}{2} u^\top H_{\mathrm{an}}(x_0;r) u + c_{\mathrm{an}}(x_0;r,\uref)^\top u,
\end{equation}
where, by removing the dependence on $x_0$, $r$, and $\uref$ for notational simplicity, we have
\begin{equation}
H_{\mathrm{an}} = 2(S^\top S + R), \qquad c_{\mathrm{an}} = 2(S^\top\rho_0 - R\uref).
\label{eq:anchor}
\end{equation}
The curvature matrix $H_{\mathrm{an}}$ represents the classic Gauss--Newton approximation of the surrogate's exact Hessian
\begin{equation}
\nabla_u^2 J_1(0) = 2(S^\top S + R) + 2\sum_i \rho_{0,i} \nabla_u^2 \bigl[\rho(F(x_0,u);r)\bigr]_i\Big|_{u=0},
\end{equation}
with the second-order tensor term dropped. Matrix $H_{\mathrm{an}}$ retains the leading-order control sensitivity without requiring expensive second-order sensitivity analysis through the integration map $F$.
Moreover, since $S^\top S \succeq 0$, strict positive definiteness of the input weight $R \succeq r_f I$ with $r_f > 0$ directly guarantees uniform positive definiteness of $H_{\mathrm{an}}$ which, therefore, admits a lower-triangular Cholesky factor $L_{\mathrm{an}}$
\[
H_{\mathrm{an}} = L_{\mathrm{an}} L_{\mathrm{an}}^\top, \qquad (L_{\mathrm{an}})_{ii} \ge \sqrt{2r_f} > 0.
\]
The learning problem is thus cast in terms of predicting the residuals $\Delta L$ and $\Delta c$
on the Cholesky factor and the linear term, respectively, ensuring that the resulting matrix $H_\theta$ is positive definite during training and at inference.

\subsection{Residual parameterization}
\label{sec:param}
Let $z=\mathrm{MLP}_\theta(\phi(x_0,r))$ be a neural network with 
outputs 
\[
  \Delta\ell=W_Lz+b_L\in\R^{n_L},\qquad
  \Delta c=W_cz+b_c\in\R^{n_u}.
\]
where $n_L=n_u(n_u+1)/2$, define
$\Delta L=\mathrm{tril}(\Delta\ell)$, and let
$o=\mathrm{sp}^{-1}\bigl(\mathrm{diag}\,L_\an\bigr)$. 
We parameterize the Cholesky factor $L$ of $H_\theta$ as
\[
  L_{ij}=\begin{cases}
    \mathrm{sp}\bigl((\Delta L)_{ii}+o_i\bigr)+\epsilon_L, & i=j,\\
    (L_\an)_{ij}+(\Delta L)_{ij}, & i>j,\\
    0, & i<j,
  \end{cases}
\]
with $H_\theta=LL^\top$ and $c_\theta=c_\an+\Delta c$, where $\epsilon_L>0$ is a small
numerical safeguard. The offset $o$ centers the diagonal head on
$\mathrm{diag}\,L_\an$, so that the network output acts as a correction to the
analytic model \eqref{eq:anchor} in both the diagonal and off-diagonal entries.
Since $\mathrm{sp}$ returns a positive value for any input, 
every diagonal entry of $L$ is strictly positive
for any network output, implying also that $H_\theta=LL^\top\succ0$ by
construction and the QP~\eqref{eq:qp} strongly convex for all $\theta$. 

\subsection{CBF barrier coefficients}
\label{sec:gains}

The HOCBF constraints~\eqref{eq:hocbf2} are parameterized by the positive
coefficients $\gamma_k$. We consider two variants of the policy,
which differ only in how these coefficients are set.

\paragraph*{Fixed-gain model}
The coefficients $\gamma_k$ are fixed to the constant values used by
the reference NMPC controller that solves~\eqref{eq:ocp}. In this variant the
learnable parameters $\theta$ affect only the QP cost through $H_\theta$ and
$c_\theta$ as described in Section~\ref{sec:param}.

\paragraph*{Learned-gain model}

We augment the network
$z=\mathrm{MLP}_\theta(\phi(x_0,r))$ from Section~\ref{sec:param}
with an additional linear head
\[
  \gamma_k
  \;=\;
  \mathrm{sp}\!\bigl(w_{\gamma_k}^\top z + b_{\gamma_k}\bigr)
    + \gamma_{\min},
\]
where $\mathrm{sp}$ denotes the softplus function and $\gamma_{\min}>0$ is a
small constant that lower-bounds each coefficient. The weights
$w_{\gamma_k}$ and biases $b_{\gamma_k}$ are part of the learnable parameter
vector~$\theta$ and are trained jointly with the cost heads $(\Delta\ell,
\Delta c)$.

To initialize the learned gains at the reference values
$\bar\gamma_k$ used in the fixed-gain model, we choose
$\gamma_{\min}<\bar\gamma_k$ and set
$b_{\gamma_k}=\mathrm{sp}^{-1}(\bar\gamma_k-\gamma_{\min})$,
$w_{\gamma_k}=0$, so that the untrained network reproduces the fixed-gain
policy.

\begin{remark}
In both variants the coefficients $\gamma_k$ enter the discrete-time
HOCBF constraints~\eqref{eq:hocbf2} as constant scalars at each control step;
they are \emph{not} interpreted as state-dependent class-$\mathcal{K}$
functions inside the continuous-time CBF cascade. Treating them as such would
require additional Lie-derivative terms when forming $\dot\psi_1$, which we
avoid by design.
\end{remark}

\subsection{Training}
\label{sec:training}
Let a dataset
$\mathcal{D}=\{(x_0^{(i)},r^{(i)},u_0^{\star(i)})\}_{i=1}^{M}$
be collected offline by solving the finite-horizon problem~\eqref{eq:ocp}
with the HOCBF constraints~\eqref{eq:hocbf2} enforced at every prediction
node. Each sample contains an initial state, a reference, and the
corresponding optimal first input. The training objective is to minimize
\begin{equation}
\begin{aligned}
  \mathcal{L}&=\frac1M\sum_{i=1}^{M}\bigl\lVert\hat u_0^{(i)}-u_0^{\star(i)}\bigr\rVert^2,\\
  \hat u_0^{(i)}&=\arg\min_{u\in\calA(x_0^{(i)})}\ \half u\T H_\theta u + c_\theta\T u.
\end{aligned}
\label{eq:loss}
\end{equation}
which is solved by employing a differentiable primal-dual interior-point
method~\cite{tracy2024}.
Note that the layer enforces both the input bounds and the HOCBF rows
\eqref{eq:hocbf2} on $\hat u_0^{(i)}$ independently of the network output,
since these define $\mathcal{A}(x_0^{(i)})$ in \eqref{eq:qp}.

To ensure a fair evaluation, we partition the data by scenario (i.e., by distinct initial condition and reference pair) rather than by individual time steps. This prevents the model from being evaluated on time steps that belong to a trajectory it has already seen during training, which would inflate accuracy. The learned mapping $(x_0, r) \mapsto (H_\theta, c_\theta)$ is trained purely offline by supervised regression on the  pre--computed optimal solutions using \eqref{eq:loss}.

\section{Case Study: Surface Vessel Path Tracking with Obstacle Avoidance}
\label{sec:vessel}

\subsection{System model}

The plant, simulating a Quarterscale Roboat \cite{wang2018}, is a 3-DOF surface vessel in Fossen form \cite{fossen2011}, with the
state augmented by the path arc-length parameter $s$, so that
$x=[X,Y,\psi,u,v,r,s]\T\in\R^7$. The input consists of $n_u=4$ thruster forces
with $|f_i|\le6$\,N, mapped to the body wrench by $\tau=Bf$, where
$B=\left[\begin{smallmatrix}1&1&0&0\\0&0&1&1\\a/2&-a/2&b/2&-b/2\end{smallmatrix}\right]$
with $a=0.45$\,m and $b=0.90$\,m. The continuous-time dynamics are the full
nonlinear rigid-body equations including Coriolis terms,
\[
\begin{aligned}
  \dot X&=u\cos\psi-v\sin\psi,\quad \dot Y=u\sin\psi+v\cos\psi,\\
  \dot\psi&=r,\quad \dot s=u,\\
  \dot u&=(\tau_1+m_{22}vr-d_{11}u)/m_{11},\\
  \dot v&=(\tau_2-m_{11}ur-d_{22}v)/m_{22},\\
  \dot r&=(\tau_3-(m_{22}-m_{11})uv-d_{33}r)/m_{33},
\end{aligned}
\]
with $M=\mathrm{diag}(12,24,3)$, $D=\mathrm{diag}(6,8,0.6)$, and $F$ obtained by one RK4 step at $\Delta t=0.1$\,s. Writing
$\dot x=f_c(x)+g_c f$, the input gain
$g_c=[0_{3\times4};M^{-1}B;0_{1\times4}]$ is state-independent. 
Note that
$B$ is $3\times4$ of rank $3$, since the thruster combination
$(1,-1,-0.5,0.5)$ produces zero wrench. Consequently $S\T S$ is singular at
every state, and $H_\an\succ0$ follows entirely from $R=r_fI$ with $r_f>0$.

\subsection{MPC problem setup}

The task is to follow the path $Y = \sin X + y_0$ at a desired surge speed
$u_{\mathrm{des}}$ \cite{gonzalez2025}. Denoting by $\gamma_p(s)$ the path tangent and by $y_e$
the cross-track error, the stage cost is
\[
\begin{aligned}
  \ell(x) = {}& q_{y_e}\,y_e^2 + q_r\,r^2 + q_u(u - u_{\mathrm{des}})^2
              + r_f\lVert f\rVert^2 \\
            & {} + q_\psi\bigl[(\sin\psi - \sin\gamma_p)^2
              + (\cos\psi - \cos\gamma_p)^2\bigr],
\end{aligned}
\]
with $q_{y_e}=20$, $q_r=0.1$, $q_\psi=10$, $q_u=200$, and $r_f=1$. The
heading term uses the $(\sin,\cos)$ difference to obtain a smooth,
$2\pi$-periodic error. The cost has the form~\eqref{eq:cost} with control
input~$f$ and $R = r_f I_4$, and the residual used by the analytic anchor is
\[
\rho(x) = \begin{bmatrix}
  \sqrt{q_{y_e}}\,y_e \\
  \sqrt{q_r}\,r \\
  \sqrt{q_u}\,(u - u_{\mathrm{des}}) \\
  \sqrt{q_\psi}\,(\sin\psi - \sin\gamma_p(s)) \\
  \sqrt{q_\psi}\,(\cos\psi - \cos\gamma_p(s))
\end{bmatrix}.
\]

\paragraph*{Safety constraints}
Each circular obstacle~$i$ has centre~$c_i$ and radius~$R_i$, inflated by the
bounding-disc radius of the vessel
$r_{\mathrm{ego}} = \tfrac{1}{2}\sqrt{L^2 + W^2} = 0.50$\,m. The
corresponding barrier function is
$h_i(x) = \lVert p - c_i\rVert^2 - (R_i + r_{\mathrm{ego}})^2$ with
$p = (X, Y)$. Because $h_i$ depends on position only and the thrusters act on
the accelerations $(\dot u, \dot v, \dot r)$, the control input does not
appear until the second time derivative of~$h_i$; the barrier has relative
degree two and \eqref{eq:hocbf2} applies.

To express the input-dependent term, we resolve the relative position in the
body frame,
$\delta_b = R_2(\psi)^\top(p - c_i) = (\delta_\parallel,\,\delta_\perp)$,
giving
\begin{equation}
  \frac{\partial\ddot h_i}{\partial f}
    = 2\bigl[\tfrac{\delta_\parallel}{m_{11}},\;
              \tfrac{\delta_\parallel}{m_{11}},\;
              \tfrac{\delta_\perp}{m_{22}},\;
              \tfrac{\delta_\perp}{m_{22}}\bigr],
  \label{eq:vrow}
\end{equation}
which has a direct geometric reading: surge thrust affects the barrier in
proportion to the along-track offset~$\delta_\parallel$, and sway thrust in
proportion to the cross-track offset~$\delta_\perp$.

Each obstacle contributes one constraint row. Combined with the $2n_u = 8$
thruster-box rows, the QP has $4$~variables and $8 + n_{\mathrm{obs}}$
inequalities ($= 14$ for $n_{\mathrm{obs}} = 6$). The problem size is
independent of the horizon~$N$ but grows with the number of active barriers.

\subsection{Data generation and training}

The reference controller is a multiple-shooting instantiation of \eqref{eq:ocp} in CasADi
solved by IPOPT \cite{wachter2006}, with $N=40$, gains
$(\gamma_1,\gamma_2)=(0.5,0.5)$ and no state bounds, so that $\calA$ contains
exactly the thruster box and the HOCBF rows reproduced by the single-step QP. A
second reference is \code{acados} SQP-RTI \cite{verschueren2022} on the same
problem. We compare four learned policies, which differ only in which part of
\eqref{eq:qp} is learned:
\begin{itemize}[leftmargin=1.2em]
  \item \textbf{Direct policy}: features $\to f_{\max}\tanh(\cdot)$, no QP;
  \item \textbf{BarrierNet} \cite{xiao2023}: $H=I$ fixed, $c=-u_{\mathrm{nom}}$
        and gains learned;
  \item \textbf{Amortized}: residual on the analytic parameters, gains fixed at
        the reference-controller values;
  \item \textbf{Amortized}$+\alpha$: residual on the analytic parameters, gains
        learned.
\end{itemize}

All policies share a $2\times64$ ReLU backbone, except for the direct policy which has a bigger backbone of $2\times128$ to compensate for the lack of the final QP layer; they operate on a $29$-dimensional normalized
feature vector containing body velocities, surge, cross-track and heading
errors, absolute pose, and, per obstacle, the relative centre in the body frame
and the radius. The body frame is used because \eqref{eq:vrow} is expressed in
exactly that quantity.

Each scenario is defined by the tuple $(x_0,\,k_x,\,y_0,\,\uref,\,\{c_i,R_i\}_{i=1}^{n_{\mathrm{obs}}})$
and rolled out in closed loop under the reference controller for at most $1000$ steps ($100$\,s). 
A scenario is included in the training dataset if it ran
to the step limit or left the workspace ahead of the last obstacle, i.e., if it
traversed the course; rollouts ending in a collision, in a workspace exit
before the obstacles are cleared, or in a solver failure are discarded in full,
including their transitions. 
Each model is trained via supervised learning on the dataset of the reference controller
for $120$ epochs using Adam \cite{kingma2014}. at
learning rate $10^{-3}$ and batch size $256$, with three seeds, and with automatic
differentiation in JAX \cite{jax2018}. 
Training takes on average $6.8$ minutes per model/seed on a single NVIDIA QUADRO RTX 6000 GPU.

\subsection{Results}
\label{sec:results}

\begin{table}[t]
\caption{Closed-loop results on the $60$ held-out scenarios ($3$ seeds,
$180$ rollouts). Cost ratio is relative to the IPOPT reference controller on the same
scenario.}
\label{tab:main}
\centering\footnotesize
\setlength{\tabcolsep}{2.5pt}
\begin{tabular}{lrrrrr}
\toprule
Method & Cost & Coll. & Pen. & Mean & Speed-up \\
       & ratio & /180  & [m]  & [ms] & [$\times$] \\
\midrule
 NMPC (IPOPT)   & $1.000$ & $0$ & $0$ & $33.38$ & $1$ \\
\code{acados} SQP-RTI & $0.983$ & $0$ & $0$ & $15.01$ & $2.2$ \\
\midrule
Direct policy (no QP) & $16.22\pm14.02$ & $172$ & $1.280$ & $0.121$ & $276$ \\
BarrierNet \cite{xiao2023}            & $1.933\pm0.277$ & $6$ & $3\!\cdot\!10^{-5}$ & $0.274$ & $122$ \\
Amortized             & $3.288\pm1.466$ & $\mathbf{0}$ & $\mathbf{0}$ & $0.284$ & $118$ \\
Amortized $+\alpha$   & $\mathbf{1.366\pm0.210}$ & $\mathbf{0}$ & $\mathbf{0}$ & $0.283$ & $118$ \\
\bottomrule
\end{tabular}
\end{table}

\begin{figure*}[t]
\centering
\includegraphics[width=\textwidth]{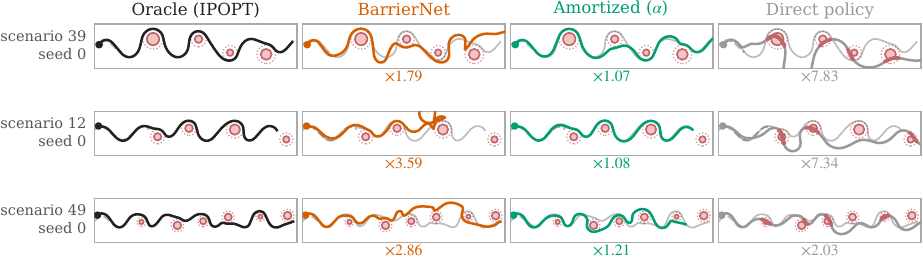}
\caption{Held-out scenarios (rows) under the reference controller and three learned
policies (columns). Cells in the same row share axis limits, set by the IPOPT reference trajectory and the obstacle discs; the IPOPT reference trajectory is shown underneath
in grey, the number in each cell is the cost ratio of that scenario, and the
steps spent inside an inflated obstacle disc are overdrawn in the obstacle
colour. The Amortized$+\alpha$ trace exhibits minor deviations from the reference controller; BarrierNet leaves the path for long detours and in one
scenario loops back on itself, which is where its additional cost accrues; the
direct policy drives through the obstacles.}
\label{fig:traj}
\end{figure*}

\begin{figure}[t]
\centering
\includegraphics[width=\columnwidth]{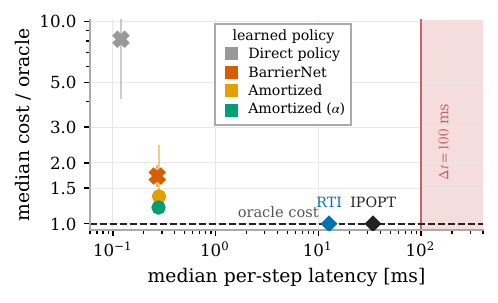}
\caption{Median cost ratio against median per-step solve time, both on
logarithmic axes. Bars span the interquartile range of the cost ratio and a
cross marks a policy that collided in at least one rollout; the shaded band
marks solve times that exceed the sampling period.}
\label{fig:results}
\end{figure}

Closed-loop tracking performance, safety, and execution times are evaluated across $60$ held-out scenarios over three random seeds ($180$ rollouts total) within the same simulation environment used for data collection. These nominal results are summarized in Table~\ref{tab:main} and Figs.~\ref{fig:traj}--\ref{fig:results}; controller robustness under external disturbances is evaluated in a separate study by simulating the system and controllers in a ROS
environment.

Results for learned policies in Table~\ref{tab:main} are averaged over three seeds; $\pm$ denotes the standard deviation across per-seed means. Timings exclude compilation and the first rollout step.
\paragraph*{Tracking Performance}
As shown in Table \ref{tab:main}, \mbox{Amortized$+\alpha$} achieves the highest tracking fidelity among all learned approaches, yielding a median cost ratio of $1.202$ relative to the IPOPT expert and placing $18.3\%$ of the test tasks within $10\%$ of the reference cost. The performance degradation is concentrated in a small fraction of difficult scenarios ($p_{90} = 1.544$), rather than a systematic bias across tasks. In contrast, BarrierNet incurs substantial suboptimality by taking overly conservative detours or looping trajectories (Fig.~\ref{fig:traj}).

\paragraph*{Safety and Constraint Satisfaction}
The QP safety layer is critical for closed-loop feasibility: the unconstrained direct policy fails catastrophically, colliding in $172$ of $180$ rollouts with penetrations up to $1.28$\,m. Conversely, both amortized formulations guarantee zero collisions across all evaluations. While BarrierNet records minor contact in six rollouts, the penetration depth is negligible ($3.2\times 10^{-5}$\,m), reflecting discretization effects and finite solver tolerance at the boundary rather than deliberate constraint violations.

\paragraph*{Computational Efficiency and Real-Time Feasibility}
Solving the $4$-variable, $14$-row QP adds only $\approx 0.16$\,ms per step over the unconstrained backbone. The resulting execution time of $\approx 0.28$\,ms provides an average speedup of $118\times$ over IPOPT and $53\times$ over \code{acados} SQP-RTI (Table~\ref{tab:main}). More importantly for real-time guarantees, the learned policies exhibit narrow latency distributions (Fig.~\ref{fig:results}), with a worst-case execution time of $3.8$\,ms across all rollouts. This remains well below the $\Delta t = 0.1$\,s sampling budget, whereas IPOPT occasionally violates real-time deadlines with tail latencies up to $378$\,ms.

\paragraph*{Scalability with horizon length}
\begin{table}[!t]
\caption{Horizon sweep on the scenarios, with three seeds per horizon.  Imitation error is the
best validation MSE of the learning objective \eqref{eq:loss},
averaged over seeds. }
\label{tab:horizon}
\centering\footnotesize
\setlength{\tabcolsep}{3.5pt}
\begin{tabular}{lrrrrr}
\toprule
 & $N{=}10$ & $N{=}20$ & $N{=}40$ & $N{=}60$ & $N{=}80$ \\
\midrule
\multicolumn{6}{l}{\emph{Imitation error} $[\times10^{-3}]$}\\
BarrierNet            & $0.47$ & $2.39$ & $4.92$ & $8.06$ & $17.73$ \\
Amortized             & $0.18$ & $1.17$ & $3.57$ & $6.54$ & $14.14$ \\
Amortized $+\alpha$   & $0.20$ & $1.06$ & $3.60$ & $6.36$ & $14.92$ \\
\bottomrule
\end{tabular}
\end{table}

\begin{figure}[t]
\centering
\includegraphics[width=\columnwidth]{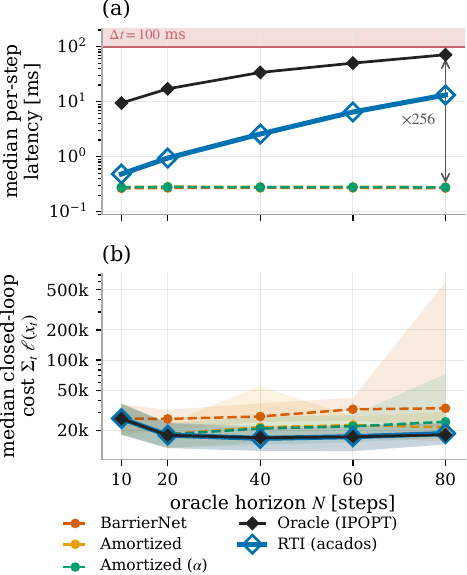}
\caption{Horizon sweep. (a) Median per-step solve time against the reference
horizon $N$.(b) Closed-loop cost
accumulated along the realised trajectory over the full
$1000$-step episode. Plotted is the
median over the held-out scenarios, training seeds
averaged per scenario first, with bands spanning the interquartile range
across those scenarios.}
\label{fig:horizon}
\end{figure}

As the prediction horizon has no direct effect on the computational structure of the learned policy, we therefore investigate how increasing $N$ affects the reference solution, the resulting imitation problem, and the performance of the learned controllers. The complete pipeline is evaluated for $N\in{10,20,40,60,80}$, with all other settings unchanged.

As shown in Table~\ref{tab:horizon} and Fig.~\ref{fig:horizon}, the per-step solve time
of the QP-based policies is essentially independent of $N$,
whereas the solve time of the reference controller increases strongly with the horizon. Consequently, the amortization factor grows from roughly $34\times$ at $N=10$ to $256\times$ at $N=80$ (Fig.~\ref{fig:horizon}a). In contrast, most of the reference controller's performance improvement is obtained between $N=10$ and $N=20$, with only minor changes beyond $N=40$.

Longer horizons nevertheless make imitation harder. 
The closed-loop cost ratio of the learned policies (Fig.~\ref{fig:horizon}b) increases with
$N$, while the open-loop imitation error (Table~\ref{tab:horizon}) grows
substantially. This indicates that longer-horizon solutions induce more complex decision boundaries, making local regression increasingly difficult. The largest-horizon failures are consistent with this effect: some rollouts deviate substantially from the reference trajectory without violating the obstacle constraints. Thus, the degradation is primarily a property of learning against a more complex target rather than of the QP safety layer.

The available safety margin also decreases with $N$: the reference controller increasingly exploits clearance near obstacles, with the smallest margin becoming particularly small at $N=80$. Correspondingly, rare contacts appear for the QP-based policies only at the longer horizons, but remain in the same grazing regime observed in Section~\ref{sec:results}.

Finally, closed-loop costs are strongly heavy-tailed because a single large tracking excursion can dominate the episode cost. We therefore report medians and interquartile ranges in Table~\ref{tab:horizon} and Fig.~\ref{fig:horizon}.

\paragraph*{Robustness to disturbances}
Finally, our proposed controller (Amortized$+\alpha$) and the reference NMPC are tested in disturbed scenarios with currents, winds and waves, modelled as stochastic processes \cite{gonzalez2022}. These disturbances act on the vessel as unseen-during-training external forces, and also act on the floating obstacles, making them dynamic and thus invalidating the stationarity assumption underlying the HOCBF constraints. As shown in Table \ref{tab:disturbed-results}, the reference NMPC violates the 100ms budget on 33 ticks and collides in 9.3\% of runs, which drive up its average closed-loop cost. Amortized$+\alpha$ achieves a lower closed-loop cost and lower collision rate, showing a promising indication of its generalization ability.

\begin{table}[t]
\caption{Disturbed-condition results across 25 scenarios, averaged
over $3$ disturbed realizations per scenario.}
\label{tab:disturbed-results}
\centering\footnotesize
\setlength{\tabcolsep}{3pt}
\resizebox{\columnwidth}{!}{%
\begin{tabular}{lrrrrr}
\toprule
Controller & Solve & Max & $>100\,$ms & Cost & Collision \\
           & [ms]  & [ms] & [ticks] &     & [\%] \\
\midrule
NMPC (IPOPT) & $19.99 \pm 1.03$ & $211.83$ & $33$ & $11686$ & $9.3$ \\
Amortized $+\alpha$    & $1.04 \pm 0.04$  & ${2.53}$ & $\mathbf{0}$ & $\mathbf{10522}$ & $\mathbf{2.7}$ \\
\bottomrule
\end{tabular}%
}
\end{table}

\section{Case Study: Planar Manipulator with Whole-Body Avoidance}
\label{sec:second}

\subsection{System model}
\label{sec:armmodel}

The plant is a 3-DoF planar manipulator derived from the
\code{trs\_so\_arm100} model in \code{mujoco\_menagerie}. The prediction model state is
$x = [q^\top, \dot{q}^\top]^\top \in \mathbb{R}^6$ and the control input is
the joint acceleration $u = \ddot{q} \in \mathbb{R}^3$, converted to torques
via inverse dynamics:
\begin{equation}
  \tau = M(q)\,u + \tau_b(q, \dot{q}), \quad
  \lVert\tau\rVert_\infty \le \tau_{\max} = 3.5\;\mathrm{Nm},
  \label{eq:armtau}
\end{equation}
where $M(q)$ is the joint-space inertia matrix and $\tau_b$ collects Coriolis,
centrifugal, gravitational, and damping terms. Under a zero-order hold with
$\Delta t = 0.02$\,s the discrete dynamics are the linear kinematic map
$x_{k+1} = [q_k + \Delta t\,\dot{q}_k + \tfrac{\Delta t^2}{2}u_k;\;
\dot{q}_k + \Delta t\,u_k]$. Unlike static box constraints on~$u$, the torque
limit~\eqref{eq:armtau} induces state-dependent polytopic input bounds
through~$M(q)$. To assess robustness, the MuJoCo simulation includes an
unmodeled dry-friction torque of $0.1$\,Nm per joint at a $2$\,ms physics
substep ($10$~substeps per control period).

\subsection{MPC problem formulation}

The objective is to track a circular end-effector path of radius~$R_c$
centred at~$p_c$ at tangential speed~$v_c$. To fully constrain the 3-DoF
kinematics and resolve self-motion redundancy, the tool orientation
$\beta(q) = \angle(p_{ee} - p_w)$ (defined by the wrist pivot~$p_w$ and the
tool link length $d_t = 0.165$\,m) is tracked simultaneously.

Let $\hat{n} = (p_{ee} - p_c)/\lVert p_{ee} - p_c\rVert$ be the radial unit
vector and $\hat{n}^\perp$ its tangent-direction normal. The reference position
and velocity are defined without an explicit arc-length state as
\[
  p_{\mathrm{ref}} = p_c + R_c\,\hat{n}, \quad
  v_{\mathrm{ref}} = v_c\,\hat{n}^\perp
    - k_n\bigl(\lVert p_{ee} - p_c\rVert - R_c\bigr)\hat{n},
\]
where $k_n > 0$ drives radial convergence. The tool-orientation reference
$\beta_{\mathrm{ref}}(\sigma)$ is parameterized as a second-order Fourier
series ($H = 2$) in the phase angle
$\sigma = \operatorname{atan2}(\hat{n}_y, \hat{n}_x)$, fitted offline from inverse kinematics evaluated around the path. Its rate combines a feedforward and a feedback
term:
$\dot\beta_{\mathrm{ref}} = \tfrac{v_c}{R_c}
  \tfrac{\partial\beta_{\mathrm{ref}}}{\partial\sigma}
  - k_\beta\,\mathrm{wrap}(\beta - \beta_{\mathrm{ref}})$.

The stage cost penalizes the tracking residual
\[
  \rho(x) = \begin{bmatrix}
    \sqrt{w_p}\,(p_{ee} - p_{\mathrm{ref}}) \\
    \sqrt{w_v}\,(J_{ee}\dot{q} - v_{\mathrm{ref}}) \\
    \sqrt{w_p}\,d_t\,\mathrm{wrap}(\beta - \beta_{\mathrm{ref}}) \\
    \sqrt{w_v}\,d_t\,(\dot\beta - \dot\beta_{\mathrm{ref}}) \\
    \sqrt{w_{\dot q}}\,\dot{q}/\dot{q}_{\max}
  \end{bmatrix},
\]
where $d_t$ converts orientation errors to equivalent tip displacements. The
full stage objective is
$\lVert\rho(x)\rVert^2 + r_a\,\lVert u/\bar{a}\rVert^2$, with
$\bar{a}$ a per-joint normalization of the acceleration input.
Weights: $w_p = 4{\times}10^3$, $w_{pN} = 2{\times}10^4$,
$w_v = 5{\times}10^2$, $w_{\dot q} = 0.1$, $r_a = 0.1$,
$k_n = k_\beta = 3\;\mathrm{s}^{-1}$.

\paragraph*{Collision avoidance}
Each of the three links is bounded by $3$~spheres ($9$~total; worst-case
clearance to the true link geometry: $1.98$\,mm). For sphere~$j$ at
position~$p_j(q)$ with radius~$R_{s,j}$ and circular obstacle~$i$ at~$c_i$
with radius~$R_i$, the barrier function
$h_{ij}(q) = \lVert p_j(q) - c_i\rVert^2 - (R_i + R_{s,j})^2$ has relative
degree two with respect to the acceleration input~$u$. Applying the
high-order CBF condition yields the affine constraint
\[
  \begin{aligned}
    2(p_j - c_i)^\top J_j(q)\,u
    &\ge -\gamma_2(\dot{h}_{ij}) - \gamma_1(h_{ij}) \\[-1pt]
    &\quad{} - 2\lVert J_j\dot{q}\rVert^2
      - 2(p_j - c_i)^\top\dot{J}_j\dot{q},
  \end{aligned}
\]
where $J_j = \partial p_j/\partial q$ and $(\gamma_1, \gamma_2)$ are
class-$\mathcal{K}$ gains.

\paragraph*{Kinematic and actuator bounds}
Joint-position limits $\bar{q} - q \ge 0$ (relative degree two) produce
$-u \ge (\gamma_1 + \gamma_2)\,\dot{q} - \gamma_1\gamma_2(\bar{q} - q)$; velocity limits
$\dot{q}_{\max} - \dot{q} \ge 0$ (relative degree one) enter as first-order
CBF constraints; and torque limits are imposed as
$\pm M(q)\,u \le \tau_{\max} \mp \tau_b(q, \dot{q})$. For
$n_{\mathrm{obs}} = 2$ obstacles the QP has
$6\;\text{(torque)} + 18\;\text{(collision)} + 12\;\text{(kinematics)} = 36$
inequality rows per step. The reference NMPC is solved over $N = 25$ with
CasADi/IPOPT, using class-$\mathcal{K}$ gains $(12, 12)$ for obstacles,
$(8, 8)$ for joint limits, and $8$ for velocity limits.

\subsection{Data generation and training}

Training scenarios are generated by rejection sampling: candidate obstacle
placements are accepted only if the obstacle intrudes $2$--$15$\,mm into the
swept volume of the arm's bounding spheres along the nominal trajectory,
ensuring every scenario is near-collision. Obstacle radii are drawn from
$\mathcal{U}[12, 45]$\,mm and speeds from
$\mathcal{U}[0.08, 0.16]$\,m/s. This yields $200$~training and $60$~test
scenarios, each
completing one full lap within a $600$-step horizon. Splits are partitioned by
scenario to prevent temporal leakage, with $25\%$ of training scenarios
reserved for validation.

The network uses the same $2 \times 64$ MLP backbone as
Section~\ref{sec:vessel} ($12\,145$~parameters, $36$-dimensional input) and is
trained with Adam (batch size~$256$, gradient
clipping at~$1.0$, $120$~epochs, $3$~seeds). The learning rate is 
$10^{-4}$ with a $3$-epoch linear warm-up and cosine decay to~$1\%$.

All controllers are evaluated single-threaded on CPU (Intel Xeon W-2245
@ 3.90GHz). Total inference time includes QP-parameter assembly (${\sim}33\%$ of the total), the neural forward
pass, and the QP solve; the network and solve together take $0.9$\,ms.

\subsection{Results}
\label{sec:armresults}

\begin{figure}[!t]
\centering
\includegraphics[width=\columnwidth]{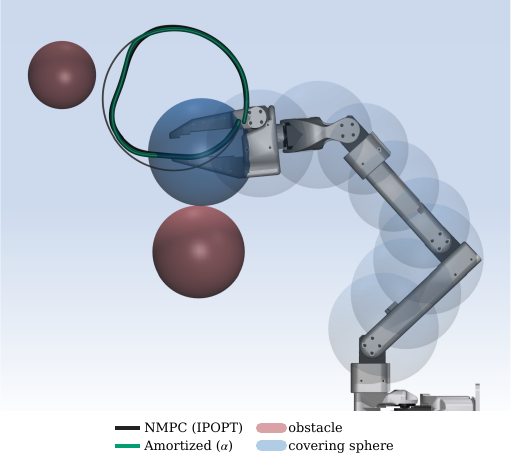}
\caption{Traversed paths for the tightest test scenario ($8.5$\,mm obstacle clearance to the nominal circle). The policy safely circumvents the obstacle via whole-body avoidance (wrist sphere closest approach shown), maintaining safety margin throughout.}
\label{fig:second}
\end{figure}

Table~\ref{tab:second} summarizes closed-loop performance across the $60$ held-out scenarios, and Fig.~\ref{fig:second} illustrates a representative trajectory for an example scenario. The \emph{Analytic QP} row uses the analytic anchor $(H_{\mathrm{an}}, c_{\mathrm{an}})$ of Section~\ref{sec:anchor} directly, with no learned residual ($\Delta L = 0$, $\Delta c = 0$) and fixed HOCBF gains $\gamma_k$, isolating the contribution of the learned residual.

\begin{table}[!t]
\caption{Closed-loop metrics on $60$ held-out scenarios (mean of $3$ seeds). Cost ratios are normalized to NMPC. Cont.\ denotes rollouts with barrier excursions ($h_{ij} < 0$), and Pen.\ is the maximum penetration into the $1.98$\,mm safety margin.}
\label{tab:second}
\centering\scriptsize
\setlength{\tabcolsep}{1.8pt}
\begin{tabular}{lrrrrrrr}
\toprule
Method & Mean & Med. & $p_{90}$ & Max & $\le1.1$ [\%] & Cont. & Pen. [mm] \\
\midrule
NMPC (IPOPT)        & $1.000$ & $1.000$ & $-$ & $-$ & $-$ & $35$ & $1.49$ \\
Analytic QP         & $1.171$ & $1.173$ & $\mathbf{1.248}$ & $\mathbf{1.338}$ & $13.3$ & $46$ & $1.82$ \\
Amortized $+\alpha$ & $\mathbf{1.106}$ & $\mathbf{1.070}$ & $1.278$ & $1.407$ & $\mathbf{63.3}$ & $\mathbf{36}$ & $\mathbf{1.76}$ \\
\bottomrule
\end{tabular}

\vspace{3pt}
\begin{tabular}{lrrrr}
\toprule
Method & Mean [ms] & Med. [ms] & $p_{99}$ [ms] & Max [ms]  \\
\midrule
NMPC (IPOPT)        & $73.5$ & $77.0$ & $113.5$ & $247.0$  \\
Analytic QP         & $3.68$ & $3.66$ & $4.03$ & $6.58$  \\
Amortized $+\alpha$ & $3.85$ & $3.79$ & $4.58$ & $7.94$  \\
\bottomrule
\end{tabular}
\end{table}

\paragraph*{Real-Time Feasibility} The reference NMPC violates the $20$\,ms control period on $100\%$ of steps (median $77.0$\,ms, worst-case $247.0$\,ms), rendering it unusable for direct feedback. In contrast, the amortized policy executes in $3.85$\,ms on average (worst-case $7.94$\,ms) with zero deadline violations. This $\approx20\times$ speedup makes the full-horizon feedback policy deployable in real time.

\paragraph*{Constraint satisfaction and safety}
No mesh-level collision occurred in any of the $60$ test rollouts for either
method. Joint-position, velocity, and torque limits were satisfied at every
control step. Both controllers exhibit small barrier-function excursions
($h_{ij} < 0$), with a worst case of $1.76$\,mm for the learned policy
versus $1.49$\,mm for NMPC. These violations are inherent to discrete-time
CBF enforcement: the barrier constraint is imposed only at the sampling
instants, so the true distance can decrease slightly between steps. Importantly,
all excursions remain well within the $1.98$\,mm conservative margin
introduced by the bounding-sphere approximation of the links, confirming that
no physical contact occurs despite the barrier violations.

\paragraph*{Closed-Loop Cost} The learned residual substantially recovers the suboptimality of the one-step horizon. The amortized policy reduces the median cost ratio from $1.173$ (analytic QP) to $1.070$, increasing the proportion of scenarios within $10\%$ of the reference cost from $13.3\%$ to $63.3\%$ (paired signed-rank $p = 9\times10^{-4}$). While distribution shift slightly degrades the upper tail ($p_{90} = 1.278$), the policy outperforms the analytic baseline across the vast majority of scenarios.

\section{Conclusions}
\label{sec:conc}

We presented an amortized NMPC framework that replaces expensive finite-horizon trajectory optimization with a fixed-size, strictly convex QP whose matrices vary over time. By combining an analytic Gauss--Newton base cost with a learned Cholesky residual, the formulation guarantees positive definiteness while preserving exact kinematic, actuator, and HOCBF safety constraints. Across the surface vessel and planar manipulator benchmarks, the policy achieves speedups of $118\times$ and $\approx 20\times$ over full NMPC on the nominal tasks, respectively (and up to $256\times$ at longer horizons), enabling real-time feedback at high control frequencies without violating collision boundaries.

\balance
\bibliographystyle{IEEEtran}
\bibliography{references}

\end{document}